\documentclass[aps,floatfix]{revtex4}
\usepackage{amsfonts}
\usepackage{amsmath}
\usepackage{amssymb}
\usepackage{mathrsfs}
\usepackage[english,activeacute]{babel}
\usepackage{graphicx}
\usepackage{subfigure}
\usepackage{multirow}
\usepackage{epsfig}
\usepackage{float}
\usepackage{color}
\usepackage{dcolumn}
\usepackage{bm}
\usepackage{amsmath,amssymb,amsthm}
\usepackage[utf8]{inputenc}
\graphicspath{{figures/}}
\ifdim\paperheight=0pt\fi

\newtheorem{theorem}{Theorem}

\newtheorem{corollary}{Corollary}
\newtheorem{remark}{Remark}

\makeatletter
\@ifclassloaded{revtex4}{%
  \setlength{\paperheight}{11in}\setlength{\paperwidth}{8.5in}%
  \AddToHook{package/nameref/before}{\let\ARXIVfix@PackageWarning\PackageWarning\let\PackageWarning\@gobbletwo}%
  \AddToHook{package/nameref/after}{\let\PackageWarning\ARXIVfix@PackageWarning}%
}{}
\makeatother
\usepackage{booktabs}
\usepackage{url}
\usepackage{hyperref}

\providecommand{\texorpdfstring}[2]{#1}
\makeatletter
\@booleanfalse\titlepage@sw
\makeatother

\begin{document}

\title{Affine reduction of quadratic Li\'enard equations to Painlev\'e~I and elliptic normal forms: an autonomous obstruction and a KdV--Burgers corollary}

\author{S. C. Mancas}
\email{stefani.mancas.civ@mail.mil}
\affiliation{University of Maryland, Laboratory for Physical Sciences, 5520 Research Park Drive, Catonsville, MD 21228, USA}

\begin{abstract}
We consider the polynomial Li\'enard family $u_{\zeta\zeta}=(a_1u+a_0)u_\zeta+b_3u^3+b_2u^2+b_1u+b_0$ under invertible fiber-preserving affine maps $u=\lambda(\zeta)W+\mu(\zeta)$, $Z=\phi(\zeta)$. A dominant-balance (Painlev\'e-test) analysis of the resulting normal form $W_{ZZ}=(AW+B)W_Z+CW^3+DW^2+EW+F$ yields the admissible leading pairs $(A,C)$ with residues and Fuchs resonances. Within this \emph{polynomial} class the only genuine Painlev\'e transcendents are $(A,C)=(0,0)$ (Painlev\'e~I) and $(0,2)$ (Painlev\'e~II); the remaining balances, where they pass the test, are reducible. For the quadratic subfamily $b_3=0$ we prove a normal-form and autonomous-obstruction theorem: conditions for reduction to $W_{ZZ}=6W^2+S(Z)$, an invariant criterion on $S'$ and $S''$ separating Painlev\'e~I from elliptic forcing, and the impossibility of genuine Painlev\'e~I under constant coefficients. As a corollary, the Korteweg--de~Vries--Burgers traveling wave reaches elliptic degeneracy on a single parameter relation, recovering meromorphic Weierstrass/rational profiles of Jeffrey--Xu and Feng. The Painlev\'e-I balance gives an accelerating-KdV profile and a bounded KdV cnoidal wave; the Painlev\'e-II balance is illustrated by the mKdV similarity wave and the KdV Miura reduction. For reducible balances we give the Riccati reduction of the $(-2,0)$ branch with exponentially varying damping, its Airy solution when the quadratic term is absent, and the third-order linearization of the $(-3,-1)$ branch for nonautonomous coefficients. We extend the deSpautz--Lerman equivalence from $u''=au+bu^3$ to the general elliptic base $u''=2\alpha u^3+6\beta u^2+6\gamma u+2\delta$, characterizing equations $y''=\alpha\mathsf{A}(y)+\beta\mathsf{B}(y)+\gamma\mathsf{C}(y)+\delta\mathsf{D}(y)+\mathsf{E}(y)y'^2$ solved by $y=F(u)$ via four linear first-order relations and one compatibility condition, with solutions built from rational functions of $\wp$.
\end{abstract}
\maketitle
\section{Introduction}
\label{sec:intro}

The Abel equation of the second kind,
\begin{equation}\label{d-3}
(w+s)\frac{dw}{du}+p+q_1w+q_2w^2+rw^3=0,
\end{equation}
with coefficients $p,q_1,q_2,r,s$ functions of $u$, has been studied since Abel \cite{a1}. Solvable cases and transformation chains are catalogued in \cite{pz,kam}, with algorithmic equivalence classes in \cite{ct1,ct2,mak1,mak2} and factorization methods for dissipative second-order equations in \cite{mr}. Linearizable Abel equations remain an active topic in integrable dynamics; \cite{Opan} treats them in connection with the Gurevich--Pitaevskii problem. The normal and canonical forms of the Abel equation, and its integrability for a constant invariant, were treated in \cite{MR2016}; Chiellini-type integrability conditions for Abel and extended Li\'enard equations are developed in \cite{MakHarko2019}, and a nonlinear superposition rule for Abel's equation that satisfies Chiellini's condition was given in \cite{StrobelReid1982}.

Painlev\'e equations enter nonlinear-wave theory by a different route. Similarity and traveling-wave reductions of integrable PDEs often possess the Painlev\'e property and reduce to nonlinear special functions rather than elementary or elliptic functions \cite{Ince,Clarkson}. Classical examples include KdV reductions to Painlev\'e~II \cite{ClarksonAiry}, radial sine--Gordon reductions to Painlev\'e~III \cite{ILT}, NLS reductions to Painlev\'e~IV \cite{Gagnon}, and Maxwell--Bloch reductions to Painlev\'e~V \cite{Burtsev,Kitaev}.

We work throughout with the \emph{polynomial} normal form \eqref{ansa2} that Ince's affine map produces. A dominant-balance analysis (Sec.~\ref{sec:ince}) derives the admissible leading pairs $(A,C)$ and shows that, within this class, the only genuine Painlev\'e transcendents are $(0,0)$ (Painlev\'e~I) and $(0,2)$ (Painlev\'e~II); the pairs with a $WW_Z$ term, where they pass the Painlev\'e test, are reducible, and the canonical equations $\mathrm{P_{III}}$--$\mathrm{P_{V}}$ lie outside the class because they require $W_Z^2/W$-type nonlinearities absent from \eqref{ansa2}. For the quadratic subfamily $b_3=0$ we prove a complete normal-form and autonomous-obstruction theorem for the Painlev\'e-I balance (Theorem~\ref{thm:obstruction}). The KdV--Burgers traveling wave is a corollary of that theorem; the in-class Painlev\'e-II balance is illustrated by the self-similar KdV Miura reduction. Classical sine--Gordon, NLS, and Maxwell--Bloch reductions to Painlev\'e~III--V appear only as broader optical context (Sec.~\ref{sec:broader}), not as members of the polynomial class.

The substitution $1/y=w+s$ converts \eqref{d-3} into the first-kind Abel equation
\begin{equation}\label{d-4}
\frac{dy}{du}=f_0(u)+f_1(u)y+f_2(u)y^2+f_3(u)y^3,
\end{equation}
with
\begin{equation}\label{d-4coeff}
f_0=r,\quad
f_1=q_2-3rs,\quad
f_2=q_1-\frac{ds}{du}-2q_2s+3rs^2,\quad
f_3=p-q_1s+q_2s^2-rs^3.
\end{equation}
Conversely, many second-order equations
\begin{equation}\label{n1p}
u_{\zeta\zeta}+f_2(u)\,u_\zeta+f_3(u)+f_1(u)\,{u_\zeta}^2+f_0(u)\,{u_\zeta}^3=0
\end{equation}
reduce to \eqref{d-4} by $u_\zeta=1/y(u(\zeta))$ \cite{pz,mr}.

When $r=0$ (equivalently $f_0=0$), Abel's original case \cite{a1} yields the second-kind equation
\begin{equation}\label{d}
(w+s)\frac{dw}{du}+p+q_1w+q_2w^2=0,
\end{equation}
which further reduces to
\begin{equation}\label{n2ppp}
\frac{dz}{du}=h_2(u)z^2+h_3(u)z^3,
\qquad
z=y\,e^{-\int q_2(u)\,du},
\end{equation}
with
\begin{equation}\label{pee2}
\begin{aligned}
h_2(u)&=\big(q_1-\tfrac{ds}{du}-2q_2s\big)e^{\int q_2(u)\,du},\\
h_3(u)&=(p-q_1s+q_2s^2)e^{2\int q_2(u)\,du}.
\end{aligned}
\end{equation}
This is equivalent to the second-order ODE
\begin{equation}\label{m1p}
u_{\zeta\zeta}+h_2(u)\,u_\zeta+h_3(u)=0,
\end{equation}
now without the cubic dissipation term ${u_\zeta}^3$ in \eqref{n1p}.

\paragraph*{Main contributions.}
\begin{enumerate}
\item A dominant-balance derivation of the admissible pairs $(A,C)$ for \eqref{ansa2}, with residue equations and Fuchs resonances (Sec.~\ref{sec:ince}, Table~\ref{tab:balances}). Within the polynomial class the only genuine Painlev\'e transcendents are $(0,0)\leftrightarrow\mathrm{P_I}$ and $(0,2)\leftrightarrow\mathrm{P_{II}}$; the remaining balances, where they pass the Painlev\'e test, are reducible, and $\mathrm{P_{III}}$--$\mathrm{P_V}$ lie outside the class.
\item A complete normal-form and obstruction theorem (Theorem~\ref{thm:obstruction}) for the quadratic Li\'enard family with $b_3=0$, limited to the affine group $\mathcal G$: necessary and sufficient conditions for reduction to $W_{ZZ}=6W^2+S(Z)$, the closed form of $S$, the invariant criterion on $S'$ and $S''$ that separates Painlev\'e~I from elliptic forcing, and the impossibility of genuine Painlev\'e~I under constant coefficients.
\item Direct physical applications: accelerating-KdV$\to\mathrm{P_I}$, bounded KdV cnoidal waves, KdV--Burgers as meromorphic elliptic comparison; in-class $\mathrm{P_{II}}$ via mKdV similarity and the KdV Miura map; Burgers as a Riccati degeneration of $(-2,0)$.
\item Explicit integration of the reducible balances: the Riccati first integral of $(-2,0)$ with exponentially varying damping, the Airy solution of $(-2,0)$ without quadratic term, and the third-order linearization of $(-3,-1)$ with coefficients depending on the independent variable (Sec.~\ref{sec:inclass}).
\item An elliptic-base equivalence theorem (Sec.~\ref{sec:elliptic-base}) extending that of deSpautz and Lerman \cite{DL1967}: every equation $y''=\alpha\mathsf{A}(y)+\beta\mathsf{B}(y)+\gamma\mathsf{C}(y)+\delta\mathsf{D}(y)+\mathsf{E}(y)y'^2$ whose coefficient functions satisfy four linear first-order relations and one compatibility condition is solved by $y=F(u)$, with $u$ a rational function of $\wp$.
\end{enumerate}
Nonlocal transformations reach further. Kudryashov and Sinelshchikov showed that the quadratic Li\'enard equation with arbitrary constant coefficients is mapped onto the equation for the elliptic functions by generalized Sundman transformations $w=F(y)$, $d\eta=G(y)\,dz$ \cite{KS2015}, gave integrability criteria for the Li\'enard equation \cite{KS2016}, and connected Li\'enard equations with the Painlev\'e--Gambier equations of types II, V and XXVII \cite{KS2017}. For the first Painlev\'e equation itself, a hodograph transformation followed by a Sundman transformation maps the solutions of a generalized Emden--Fowler equation, with coefficients depending on the independent variable, onto those of $\mathrm{P_I}$ \cite{EulerPI2007}; this construction has recently been systematized as an autonomisation of $\mathrm{P_I}$--$\mathrm{P_{IV}}$ by Sundman transformations \cite{GIP2026}. The maps used here are local and affine in the dependent variable (the group $\mathcal G$ of Sec.~\ref{sec:branch-a}); within this smaller group the elliptic reduction of an autonomous equation with $a_0\neq0$ requires one relation among its coefficients (Remark~\ref{rem:elliptic}), and the first Painlev\'e equation requires coefficients that depend on the independent variable (Theorem~\ref{thm:obstruction}).

The Abel-to-Li\'enard reduction and Ince's leading-pair list are classical \cite{Ince,mr}. What the paper adds is the derived pole data, the precise in-class correspondence, the branch-(a) theorem within $\mathcal G$, the explicit integration of the reducible balances, and the elliptic-base theorem.

\paragraph*{Organization.}
Section~\ref{sec:abel} recalls the Abel reduction, and Sec.~\ref{sec:ince} develops the Ince map with its dominant-balance analysis. The Painlev\'e-I obstruction theorem and its direct physical applications are the subject of Sec.~\ref{sec:branch-a}; the remaining in-class balances follow in Sec.~\ref{sec:inclass}, and the elliptic-base equivalence theorem in Sec.~\ref{sec:elliptic-base}. Section~\ref{sec:broader} records the Painlev\'e~III--V optical reductions as external context, and Sec.~\ref{sec:concl} concludes.

\section{Abel reduction and polynomial second-order equations}
\label{sec:abel}

The Painlev\'e property concerns the absence of movable critical singularities and does not by itself require a polynomial equation. We restrict attention to the polynomial Liénard-type family treated by Ince \cite{Ince}, and set
\begin{equation}\label{hpoly}
h_2(u)=-(a_1u+a_0),\qquad
h_3(u)=-(b_3u^3+b_2u^2+b_1u+b_0),
\end{equation}
with $a_i,b_i$ constant. Equation \eqref{m1p} then becomes
\begin{equation}\label{ansa}
u_{\zeta\zeta}=(a_1u+a_0)u_\zeta+b_3u^3+b_2u^2+b_1u+b_0.
\end{equation}
The Ince analysis below applies verbatim to the nonautonomous extension in which $a_i,b_i$ are allowed to depend on $\zeta$; in that case \eqref{ansa} is taken as the starting equation directly, since it no longer follows from the autonomous Abel reduction \eqref{m1p}.
Equations of this form arise as traveling-wave profiles of dissipative nonlinear PDEs in viscous fluids and shallow water \cite{davis,Sam2,Joh,Kud,Kamchatnov}, in nonlinear optical media \cite{Kivshar}, and as intermediate reductions in factorization methods \cite{mr}.

\subsection{Physical interpretation and scope}
\label{sec:scope}

Three logically different kinds of statement appear below, and it matters to keep them apart.
\begin{enumerate}
\item \emph{Direct polynomial reductions.} An affine map in the group $\mathcal G$ of Sec.~\ref{sec:branch-a} carries a physical ODE exactly onto \eqref{ansa2}. The branch-(a) theorem, the accelerating-KdV Painlev\'e-I profile, the KdV cnoidal wave, the Burgers shock, and the mKdV/Painlev\'e-II similarity profile are of this type.
\item \emph{Elementary/elliptic degeneracies.} Special coefficient choices produce Riccati or Weierstrass equations rather than genuine Painlev\'e transcendents. The KdV--Burgers meromorphic family is such a comparison example: it lies in the elliptic degeneracy of Theorem~\ref{thm:obstruction}, not in the Painlev\'e-I regime.
\item \emph{Canonical Painlev\'e equivalence outside the polynomial class.} The standard equations $\mathrm{P_{III}}$--$\mathrm{P_V}$ contain $W_Z^2/W$-type terms absent from \eqref{ansa2}. Their sine--Gordon, NLS, and Maxwell--Bloch realizations (Sec.~\ref{sec:broader}) are classical and are recorded only as broader optical context; they are not solutions of the polynomial normal form.
\end{enumerate}

\paragraph*{Notation on $\alpha$.}
The letter $\alpha$ is reused with a local definition in each setting: residue of a leading balance (Sec.~\ref{sec:dominant}); dissipation in KdV--Burgers \eqref{kdvb}; the Painlev\'e~II parameter in \eqref{PII}; convection in the aging spring \eqref{aging-x}; a coefficient of the elliptic base \eqref{ebase}; and a Painlev\'e~III--V parameter in Sec.~\ref{sec:broader}. It is kept (not renamed), because each use is the standard letter of its literature.

\section{Ince transformation and five admissible dominant balances}
\label{sec:ince}

Following Ince \cite{Ince}, we seek
\begin{equation}\label{ans}
u=\lambda(\zeta)W(Z)+\mu(\zeta),\qquad Z=\phi(\zeta),
\end{equation}
with $\lambda,\mu,\phi$ such that $W$ satisfies a Painlev\'e or elliptic equation. Substituting \eqref{ans} into \eqref{ansa} gives
\begin{equation}\label{ansa2}
W_{ZZ}=(AW+B)W_Z+CW^3+DW^2+EW+F,
\end{equation}
where
\begin{align}\label{triad}
A&=\frac{a_1\lambda}{\phi_\zeta}, \nonumber\\
B&=\frac{(a_0+a_1\mu)\lambda\phi_\zeta-2\lambda_\zeta\phi_\zeta-\lambda\phi_{\zeta\zeta}}{\lambda(\phi_\zeta)^2}, \nonumber\\
C&=\frac{b_3\lambda^2}{(\phi_\zeta)^2}, \\
D&=\frac{(b_2+3b_3\mu)\lambda+a_1\lambda_\zeta}{(\phi_\zeta)^2}, \nonumber\\
E&=\frac{(b_1+2b_2\mu+3b_3\mu^2+a_1\mu_\zeta)\lambda+(a_0+a_1\mu)\lambda_\zeta-\lambda_{\zeta\zeta}}{\lambda(\phi_\zeta)^2}, \nonumber\\
F&=\frac{b_0+b_1\mu+b_2\mu^2+b_3\mu^3+(a_0+a_1\mu)\mu_\zeta-\mu_{\zeta\zeta}}{\lambda(\phi_\zeta)^2}. \nonumber
\end{align}

\subsection{Dominant-balance analysis}
\label{sec:dominant}

A necessary condition for \eqref{ansa2} to be free of movable critical points is that its leading balance admit only polar movable singularities. Near a movable pole $Z=Z_*$ set $\tau=Z-Z_*$ and $W\sim\alpha\tau^{p}$ with $\alpha\neq0$ and $p<0$. Balancing the highest-degree terms of \eqref{ansa2} yields three regimes.

\paragraph*{Cubic balance $C\neq0$.}
The terms $W_{ZZ}$, $AWW_Z$, and $CW^3$ all scale as $\tau^{p-2}$ when $p=-1$, giving the residue equation
\begin{equation}\label{res-C}
C\alpha^2-A\alpha-2=0
\end{equation}
and, by linearization about $W=\alpha\tau^{-1}+\beta\tau^{r-1}+\cdots$, the Fuchs resonances $r=-1$ and $r=4+A\alpha$.

\paragraph*{Quadratic-dissipative balance $C=0$, $A\neq0$.}
Balancing $W_{ZZ}=AWW_Z$ at $p=-1$ gives $\alpha=-2/A$ and resonances $r=-1,2$.

\paragraph*{Quadratic balance $C=0$, $A=0$.}
Balancing $W_{ZZ}=DW^2$ at $p=-2$ requires $D\neq0$, with residue $\alpha=6/D$ and resonances $r=-1,6$.

Imposing that the leading coefficients be constant and compatible with a single-valued Laurent series selects Ince's five admissible dominant balances \cite[Ch.~XIV]{Ince}:
\begin{align}\label{tri}
\textbf{(a)}&\quad A=C=0, \nonumber\\
\textbf{(b)}&\quad A=-2,\ C=0, \nonumber\\
\textbf{(c)}&\quad A=-3,\ C=-1, \nonumber\\
\textbf{(d)}&\quad A=-1,\ C=1, \nonumber\\
\textbf{(e)}&\quad A=0,\ C=2.
\end{align}
Table~\ref{tab:balances} records the corresponding pole data. The list \eqref{tri} is a leading-order requirement only: arbitrary lower coefficients $B,D,E,F$ need not produce a Painlev\'e transcendent. Within the \emph{polynomial} class \eqref{ansa2} the only genuine Painlev\'e transcendents are $(0,0)$ (Painlev\'e~I, after forcing analysis) and $(0,2)$ (Painlev\'e~II, after linear-in-$Z$ forcing). The balances with $A\neq0$, where they pass the test, are reducible (Riccati or logarithmic-derivative linearizations under further coefficient constraints). The canonical equations $\mathrm{P_{III}}$--$\mathrm{P_V}$ lie outside \eqref{ansa2} because they contain $W_Z^2/W$-type nonlinearities.

\begin{table}[ht]
\centering
\caption{Dominant balances of \eqref{ansa2}: pole order $p$, residues $\alpha$, and Fuchs resonances $r$. ``Status'' refers to the polynomial class only.}
\label{tab:balances}
\begin{tabular}{ccccc}
\hline
$(A,C)$ & $p$ & residues $\alpha$ & resonances $r$ & status \\
\hline
$(0,0)$ & $-2$ & $6/D$ & $-1,6$ & Painlev\'e~I / elliptic \\
$(0,2)$ & $-1$ & $\pm1$ & $-1,4$ & Painlev\'e~II \\
$(-2,0)$ & $-1$ & $1$ & $-1,2$ & reducible (Riccati) \\
$(-3,-1)$ & $-1$ & $1,2$ & $-1,1$ / $-1,-2$ & reducible \\
$(-1,1)$ & $-1$ & $1,-2$ & $-1,3$ / $-1,6$ & reducible \\
\hline
\end{tabular}
\end{table}

\begin{figure}[ht]
\centering
\includegraphics[width=0.72\textwidth]{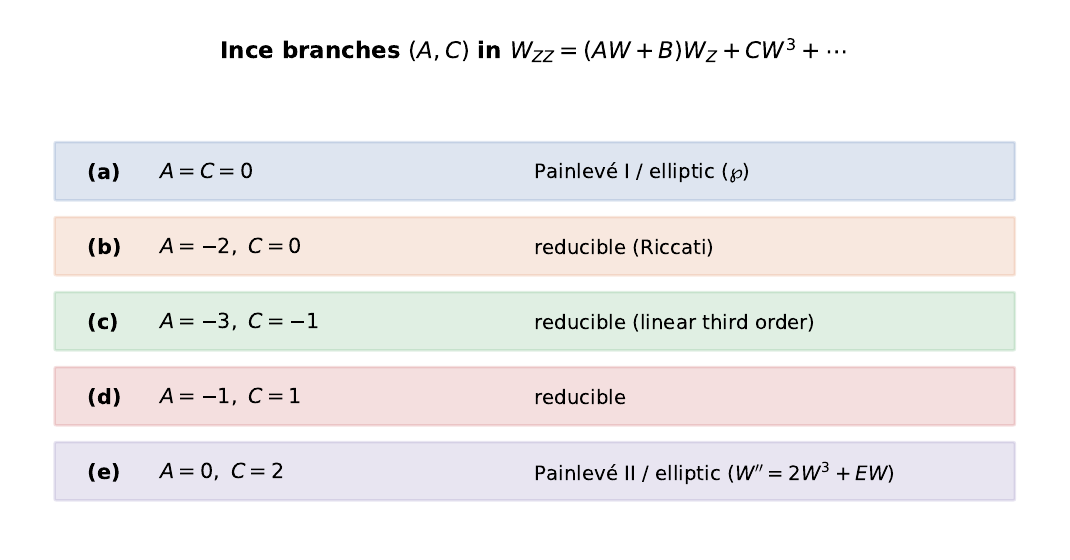}
\caption{The five admissible dominant balances \eqref{tri} for $(A,C)$ in \eqref{ansa2}. Only $(0,0)$ and $(0,2)$ yield genuine Painlev\'e transcendents inside the polynomial class; see Table~\ref{tab:balances}.}
\label{fig:branches}
\end{figure}

\section{Branch \texorpdfstring{$A=C=0$}{A=C=0}: normal form and autonomous obstruction}
\label{sec:branch-a}

This section contains the main result. Throughout we take the quadratic Li\'enard equation \eqref{ansa} with $b_3=0$,
\begin{equation}\label{lienard}
u_{\zeta\zeta}=a_0(\zeta)u_\zeta+b_2(\zeta)u^2+b_1(\zeta)u+b_0(\zeta),
\end{equation}
on an interval $I$ where the coefficients are real-analytic and $b_2(\zeta)\neq0$, and we work within the transformation group
\begin{equation}\label{group}
\mathcal G=\bigl\{\,u=\lambda(\zeta)W(Z)+\mu(\zeta),\ Z=\phi(\zeta)\ :\ \lambda,\mu,\phi\ \text{analytic on } I,\ \lambda\,\phi_\zeta\neq0\,\bigr\},
\end{equation}
of invertible fiber-preserving affine maps of the dependent variable together with reparametrizations of the independent variable.

Since $\lambda\neq0$, the condition $A=C=0$ forces $a_1=b_3=0$, consistent with \eqref{lienard}. Equation \eqref{ansa2} simplifies to
\begin{equation}\label{ansa3}
\begin{split}
W_{ZZ}={}&\frac{(a_0\lambda-2\lambda_\zeta)\phi_\zeta-\lambda\phi_{\zeta\zeta}}{\lambda(\phi_\zeta)^2}W_Z
+\frac{b_2\lambda}{(\phi_\zeta)^2}W^2\\
&+\frac{(b_1+2b_2\mu)\lambda+a_0\lambda_\zeta-\lambda_{\zeta\zeta}}{\lambda(\phi_\zeta)^2}W
+\frac{b_0+b_1\mu+b_2\mu^2+a_0\mu_\zeta-\mu_{\zeta\zeta}}{\lambda(\phi_\zeta)^2},
\end{split}
\end{equation}
which can be reduced to
\begin{equation}\label{le}
W_{ZZ}=6W^2+S(Z)
\end{equation}
by choosing $(\lambda,\mu,\phi)$ to satisfy
\begin{align}\label{triad2}
a_0&=\frac{2\lambda_\zeta}{\lambda}+\frac{\phi_{\zeta\zeta}}{\phi_\zeta}, \nonumber\\
b_1+2b_2\mu&=\frac{\lambda_{\zeta\zeta}-a_0\lambda_\zeta}{\lambda},\\
b_2&=\frac{6(\phi_\zeta)^2}{\lambda}. \nonumber
\end{align}
Integrating the first relation gives
\begin{equation}\label{lam1}
\phi_\zeta=\frac{e^{\int a_0\,d\zeta}}{\lambda^2},
\end{equation}
and substituting into the third yields
\begin{equation}\label{lam2}
\lambda(\zeta)=\sqrt[5]{\frac{6}{b_2}}\,e^{\frac{2}{5}\int a_0\,d\zeta}.
\end{equation}
A further integration produces
\begin{equation}\label{phi1}
Z=\phi(\zeta)=\frac{1}{\sqrt[5]{36}}\int b_2^{2/5}e^{\frac{1}{5}\int a_0\,d\zeta}\,d\zeta,
\end{equation}
while $\mu$ is given explicitly by
\begin{equation}\label{mu1}
\mu(\zeta)=\frac{1}{50b_2^3}\Bigl[a_0b_2\,b_{2,\zeta}-6a_0^2b_2^2+6(b_{2,\zeta})^2-5b_2\bigl(b_{2,\zeta\zeta}+5b_1b_2-2b_2\,a_{0,\zeta}\bigr)\Bigr].
\end{equation}
The forcing term in \eqref{le} is
\begin{equation}\label{las}
S(Z)=\frac{6\bigl(b_0+b_1\mu+b_2\mu^2+a_0\mu_\zeta-\mu_{\zeta\zeta}\bigr)}{b_2\lambda^2},
\end{equation}
understood as a function of $Z$ through the inverse of $Z=\phi(\zeta)$. For any analytic $S$ the leading singularities of $W_{ZZ}=6W^2+S(Z)$ are movable double poles, $W=(Z-Z_*)^{-2}-\tfrac{1}{10}S(Z_*)(Z-Z_*)^{2}-\tfrac16S'(Z_*)(Z-Z_*)^{3}+h(Z-Z_*)^{4}+\cdots$, but at the resonance $r=6$ the coefficient $h$ is arbitrary only if $S''(Z_*)=0$; otherwise logarithmic terms $(Z-Z_*)^{4}\ln(Z-Z_*)$ enter. Hence the equation has the Painlev\'e property if and only if $S''\equiv0$ \cite{Ince}. The equation coincides with the standard first Painlev\'e equation when $S$ is a nonconstant affine function of $Z$ (which can then be normalized to $S=Z$), and with the elliptic Weierstrass equation when $S$ is constant \cite{Ince,Whi}. Up to the symmetry \eqref{gauge} below, a constant forcing can be normalized to $S=0$ or $S=\pm\tfrac12$ and a nonconstant affine forcing to $S=Z$, so the three standard forms are $W_{ZZ}=6W^2$, $W_{ZZ}=6W^2\pm\tfrac12$ (elliptic) and $W_{ZZ}=6W^2+Z$ (Painlev\'e~I). The following theorem collects these observations; it is the central result of the paper.

\begin{theorem}[Normal form and autonomous obstruction]\label{thm:obstruction}
Let \eqref{lienard} be given on $I$ with real-analytic coefficients and $b_2\neq0$, and let $\mathcal G$ be the group \eqref{group}. Then:
\begin{enumerate}
\item[\textup{(i)}] \emph{(Necessity and existence.)} A transformation in $\mathcal G$ carries \eqref{lienard} into the normal form $W_{ZZ}=6W^2+S(Z)$ of \eqref{le} if and only if $(\lambda,\mu,\phi)$ satisfy the compatibility relations \eqref{triad2}; equivalently, $\lambda,\phi,\mu$ are given in closed form by \eqref{lam1}--\eqref{mu1}. The maps $\lambda$ and $\phi$ are thereby determined up to the residual symmetry
\begin{equation}\label{gauge}
(Z,W)\longmapsto(\kappa^{-1}Z+Z_0,\ \kappa^{2}W),\qquad \kappa\neq0,\ Z_0\in\mathbb R,
\end{equation}
of $W_{ZZ}=6W^2$, and $\mu$ is then determined uniquely by \eqref{mu1}.
\item[\textup{(ii)}] \emph{(Forcing.)} The forcing is given in closed form by \eqref{las}.
\item[\textup{(iii)}] \emph{(Painlev\'e/elliptic dichotomy.)} The reduction produces the standard first Painlev\'e equation $W_{ZZ}=6W^2+Z$ if and only if $S$ is a nonconstant affine function of $Z$, i.e.\ $S''(Z)\equiv0$ and $S'(Z)\neq0$; it produces the elliptic Weierstrass equation $W_{ZZ}=6W^2+\mathrm{const}$ if and only if $S'(Z)\equiv0$.
\item[\textup{(iv)}] \emph{(Autonomous obstruction.)} If the coefficients $a_i,b_i$ are constant, then $S$ is never a nonconstant affine function of $Z$. Consequently no autonomous member of \eqref{lienard} with $b_2\neq0$ is $\mathcal G$-equivalent to the standard first Painlev\'e equation; of the two standard forms, constant coefficients can realize only the elliptic one, and for $a_0\neq0$ only when the constant $K$ of \eqref{bad2} vanishes (otherwise $S=K/Z^4$ is neither constant nor affine); the genuine Painlev\'e-I forcing requires nonautonomous coefficients.
\end{enumerate}
\end{theorem}

\begin{proof}
\emph{(i)} Substituting \eqref{ans} into \eqref{lienard} produces \eqref{ansa3}. Since \eqref{le} contains neither a $W_Z$ term nor a term linear in $W$, any map in $\mathcal G$ that produces it must make the $W_Z$ and $W$ coefficients of \eqref{ansa3} vanish and the $W^2$ coefficient equal to $6$; these three requirements are, respectively, the first, second and third relations of \eqref{triad2}. These are equivalent to \eqref{lam1}--\eqref{phi1} by direct integration, and \eqref{mu1} solves the second relation of \eqref{triad2} for $\mu$. Conversely, if $(\lambda,\mu,\phi)\in\mathcal G$ satisfy \eqref{triad2} then \eqref{ansa3} reduces to \eqref{le}. The quadrature constants in \eqref{lam1}--\eqref{phi1} are exactly the scaling $\kappa$ and translation $Z_0$ in \eqref{gauge}, which are the only symmetries of $W_{ZZ}=6W^2$ preserving the leading balance; hence $(\lambda,\phi)$ are unique modulo \eqref{gauge} and $\mu$ is then fixed by \eqref{mu1}.

\emph{(ii)}--\emph{(iii)} Equation \eqref{las} is obtained by evaluating the constant term of \eqref{ansa3} under \eqref{triad2}. The equation $W_{ZZ}=6W^2+S(Z)$ is reducible to $W_{ZZ}=6W^2+Z$ by an affine change of $Z$ precisely when $S$ is affine and nonconstant, and to the autonomous elliptic equation precisely when $S$ is constant; both statements are classical \cite{Ince,Whi}.

\emph{(iv)} Suppose first $a_0\neq0$. For constant coefficients, \eqref{lam2}--\eqref{phi1} give
\begin{align}\label{triad4}
\lambda(\zeta)&=\sqrt[5]{\frac{6}{b_2}}\,e^{\frac{2a_0}{5}\zeta}, &
Z&=\phi(\zeta)&=&\frac{5}{a_0}\sqrt[5]{\frac{b_2^2}{36}}\,e^{\frac{a_0}{5}\zeta}, \nonumber\\
\mu(\zeta)&=-\frac{1}{50b_2}\bigl(6a_0^2+25b_1\bigr), &&
\end{align}
so that $\lambda=6a_0^2Z^2/(25b_2)$, and \eqref{las} becomes
\begin{equation}\label{bad2}
S(Z)=\frac{625b_2}{6a_0^4}\bigl(b_0+b_1\mu+b_2\mu^2\bigr)\frac{1}{Z^4}\equiv\frac{K}{Z^4},
\end{equation}
with $K$ constant. Thus $S''(Z)=20K/Z^6$, which is either identically zero (only when $K=0$, giving constant $S\equiv0$) or nowhere zero; in neither case is $S$ nonconstant affine. If instead $a_0=0$, then \eqref{lam2} makes $\lambda$ constant, \eqref{phi1} makes $Z$ affine in $\zeta$, and \eqref{mu1} makes $\mu$ constant, so \eqref{las} is constant. In both branches $S$ fails to be nonconstant affine, so by (iii) the standard Painlev\'e-I form is unreachable.
\end{proof}

\begin{remark}[Exceptional balances]\label{rem:except}
The hypothesis $b_2\neq0$ is essential: it is used in \eqref{lam2}--\eqref{phi1} (fifth root of $b_2$) and in the normalization $b_2\lambda=6\phi_\zeta^2$. When $b_2=0$ the quadratic term is absent and \eqref{lienard}, which has no $uu_\zeta$ term, is linear; branch~(b) of \eqref{tri} requires $a_1\neq0$. The value $a_0=0$ is the autonomous, translation-invariant subcase treated within part~(iv).
\end{remark}

\begin{remark}[Elliptic degeneracy]\label{rem:elliptic}
Theorem~\ref{thm:obstruction}(iv) does not forbid solvable autonomous reductions. Setting $K=0$ in \eqref{bad2} selects the elliptic subfamily $W_{ZZ}=6W^2$ and imposes one algebraic relation among $b_0,b_1,b_2,a_0$. This is the mechanism behind the KdV--Burgers corollary below.
\end{remark}

\subsection{Direct physical applications of branch~(a)}
\label{sec:ex-a}

\subsubsection{Accelerating KdV wave and Painlev\'e~I}
\label{sec:accel-kdv}

Genuine Painlev\'e-I forcing requires nonautonomous coefficients (Theorem~\ref{thm:obstruction}(iv)). A standard water-wave realization is the accelerating reduction of the Korteweg--de~Vries equation \cite{KdV1895}
\begin{equation}\label{kdv}
u_t+6uu_x+u_{xxx}=0.
\end{equation}
With acceleration parameter $a\neq0$ and independent variable
\begin{equation}\label{accel-z}
z=x-\tfrac12 a\,t^{2},
\end{equation}
the ansatz
\begin{equation}\label{accel-ansatz}
u(x,t)=a\,\gamma\,y(z)+\frac{a}{p}\,t
\end{equation}
with $p=6$ (which removes the explicit $t$-dependence) and $\gamma=-2/a$ reduces \eqref{kdv} to $y_{zz}=6y^2+\tfrac{a}{12}z+\mathrm{const}$, i.e.\ after a shift and a linear rescaling of $z$ (the symmetry \eqref{gauge}) to the first Painlev\'e equation
\begin{equation}\label{PI}
y_{zz}=6y^{2}+z
\end{equation}
\cite{AccelKdV}. This is a direct polynomial reduction to the $S(Z)=Z$ case of \eqref{le}; Fig.~\ref{fig:branch-a}(a) shows a regular Painlev\'e-I profile on a compact interval avoiding movable poles.

\subsubsection{KdV cnoidal wave (elliptic degeneracy)}
\label{sec:kdv-cnoidal}

Traveling waves $u(x,t)=U(\xi)$, $\xi=x-ct$, of \eqref{kdv} satisfy, after one integration,
\begin{equation}\label{kdv-tw}
U_{\xi\xi}=cU-3U^{2}+\mathcal A,
\end{equation}
which is the $a_0=0$ autonomous case of \eqref{lienard} with $b_2=-3$, $b_1=c$, $b_0=\mathcal A$. Theorem~\ref{thm:obstruction} places it in the elliptic degeneracy. The Weierstrass solution
\begin{equation}\label{kdv-wp}
U(\xi)=\frac{c}{6}-2\,\wp(\xi-\xi_0;g_2,g_3),\qquad g_2=\frac{c^2}{12}+\mathcal A,
\end{equation}
with $g_3$ fixed by the second integration constant, is equivalent, on the real period lattice compatible with bounded oscillation, to the Jacobi cnoidal wave
\begin{equation}\label{kdv-cn}
U(\xi)=U_2+(U_1-U_2)\,\mathrm{cn}^{2}\!\bigl(k(\xi-\xi_0);m\bigr),
\end{equation}
with $U_1>U_2>U_3$ the ordered roots of the cubic first integral $U_\xi^2=-2(U-U_1)(U-U_2)(U-U_3)$, $c=2(U_1+U_2+U_3)$, $k=\sqrt{(U_1-U_3)/2}$ and $m=(U_1-U_2)/(U_1-U_3)$. The solitary-wave limit $m\to1$ recovers the sech$^{2}$ soliton. Figure~\ref{fig:branch-a}(b) plots the bounded cnoidal profile and its solitary limit.

\subsubsection{KdV--Burgers meromorphic comparison}
\label{sec:kdvb-comp}

To see the theorem act on a dissipative model, take the Korteweg--de~Vries--Burgers equation
\begin{equation}\label{kdvb}
u_t+uu_x+\beta u_{xxx}=\alpha u_{xx}
\end{equation}
admits traveling waves $u(x,t)=U(\xi)$, $\xi=x-ct$, which after one integration satisfy
\begin{equation}\label{kdvb-ode}
U_{\xi\xi}=\frac{\alpha}{\beta}U_\xi-\frac{1}{2\beta}U^{2}+\frac{c}{\beta}U+\frac{\mathcal A}{\beta},
\end{equation}
matching constant-coefficient \eqref{lienard} with
\begin{equation}\label{kdvb-coeff}
a_0=\frac{\alpha}{\beta},\quad
b_2=-\frac{1}{2\beta},\quad
b_1=\frac{c}{\beta},\quad
b_0=\frac{\mathcal A}{\beta},\quad
a_1=b_3=0,
\end{equation}
and $b_2\neq0$ whenever $\beta\neq0$. Exact KdV--Burgers waves are classical \cite{Joh,JeffreyXu,Hoo,Sam2,Mac,Kud,Man2,Feng2003,Feng2005,Porubov1993,Samsonov1995}; the conditional Painlev\'e property of \eqref{kdvb} was established in \cite{HalfordVlieg}.

\begin{corollary}\label{cor:kdvb}
For \eqref{kdvb-ode} with $\alpha,\beta\neq0$, Theorem~\ref{thm:obstruction}(iv) excludes any $\mathcal G$-reduction to the standard first Painlev\'e equation. The elliptic reduction $W_{ZZ}=6W^{2}$ is attained precisely on the hypersurface \eqref{bco}, on which \eqref{kdvb-ode} admits the meromorphic Weierstrass family \eqref{sold} and its rational degeneration \eqref{sold4}.
\end{corollary}

Using \eqref{triad4} with \eqref{kdvb-coeff} gives
\begin{align}\label{triad50}
\lambda(\xi)&=-\sqrt[5]{12\beta}\,e^{\frac{2\alpha}{5\beta}\xi}, &
Z&=\phi(\xi)&=&\frac{5}{12^{2/5}}\frac{\beta^{3/5}}{\alpha}\,e^{\frac{\alpha}{5\beta}\xi}, \nonumber\\
\mu(\xi)&=c+\frac{6\alpha^{2}}{25\beta}. &&
\end{align}
The constraint $K=0$ in \eqref{bad2} fixes
\begin{equation}\label{bco}
\mathcal A=\frac{18\alpha^{4}}{625\beta^{2}}-\frac{c^{2}}{2},
\end{equation}
so real speeds require $\mathcal A\le 18\alpha^{4}/(625\beta^{2})$ and $\alpha,\beta\neq0$. Equivalently,
\begin{equation}\label{bco2}
c_{1,2}=\pm\sqrt{\frac{36\alpha^{4}}{625\beta^{2}}-2\mathcal A}.
\end{equation}
Then $W_{ZZ}=6W^{2}$ with first integral
\begin{equation}\label{en1}
{W_Z}^{2}=4W^{3}-\mathcal B
\end{equation}
and solution
\begin{equation}\label{en2}
W(Z)=\wp(Z-Z_0;0,\mathcal B)
\end{equation}
\cite{Whi}. The physical profile follows from \eqref{ans} and \eqref{triad50}:
\begin{equation}\label{sold}
U(\xi)=c+\frac{6\alpha^{2}}{25\beta}-\sqrt[5]{12\beta}\,e^{\frac{2\alpha}{5\beta}\xi}\,
\wp\!\left(\frac{5}{12^{2/5}}\frac{\beta^{3/5}}{\alpha}\,e^{\frac{\alpha}{5\beta}\xi}-Z_0;\,0,\mathcal B\right).
\end{equation}
When $\mathcal B=0$, $\wp$ degenerates to $W(Z)=1/(\mathcal C\pm Z)^{2}$, yielding the rational pulses
\begin{equation}\label{sold4}
U(\xi)=c+\frac{6\alpha^{2}}{25\beta}-\frac{12\alpha^{2}}{25\beta}\frac{1}{\left(1\pm\mathcal D e^{-\frac{\alpha}{5\beta}\xi}\right)^{2}}.
\end{equation}
For zero boundary values, $\mathcal A=0$, the speeds are $c=\pm6\alpha^2/(25\beta)$ and the additive constant $c+6\alpha^2/(25\beta)$ in \eqref{sold}--\eqref{sold4} is $0$ or $12\alpha^2/(25\beta)$. The rational waves are then
\begin{equation}\label{sold3}
u(x,t)=-\frac{12\alpha^{2}}{25\beta}\frac{1}{\bigl(1\pm\mathcal D e^{-\frac{\alpha}{5\beta}(x+\frac{6\alpha^2}{25\beta}t)}\bigr)^{2}},\qquad
u(x,t)=\frac{12\alpha^{2}}{25\beta}\left[1-\frac{1}{\bigl(1\pm\mathcal D e^{-\frac{\alpha}{5\beta}(x-\frac{6\alpha^2}{25\beta}t)}\bigr)^{2}}\right],
\end{equation}
traveling with $c=-6\alpha^2/(25\beta)$ and $c=+6\alpha^2/(25\beta)$, respectively, and the Weierstrass waves are obtained from \eqref{sold} in the same way.

\begin{figure}[ht]
\centering
\includegraphics[width=0.98\textwidth]{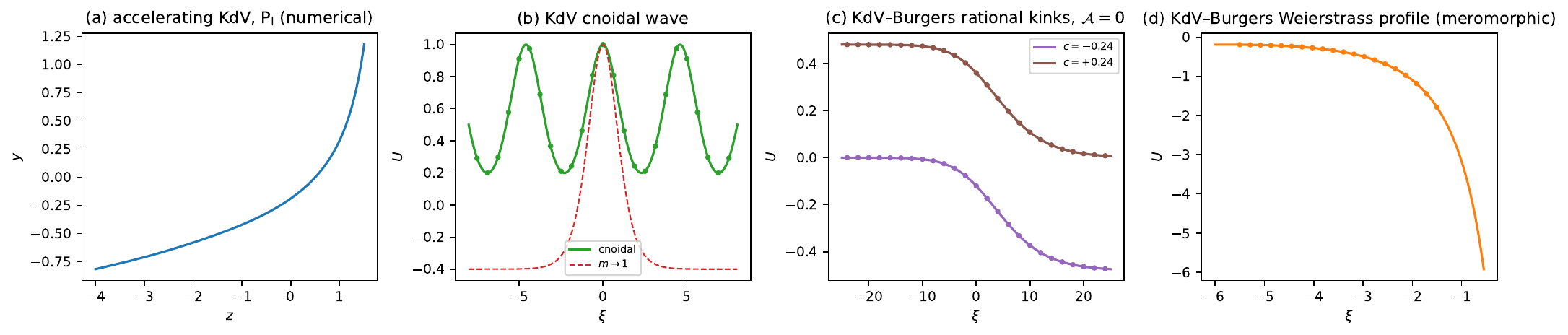}
\caption{Branch~(a) direct applications. (a)~Accelerating-KdV Painlev\'e-I profile \eqref{PI} (numerical). (b)~KdV cnoidal wave \eqref{kdv-cn} with $(U_1,U_2,U_3)=(1,0.2,-0.4)$ (line) against direct integration of \eqref{kdv-tw} (dots), and a solitary wave (dashed). (c)~KdV--Burgers rational kinks \eqref{sold3} for $\alpha=\beta=\mathcal D=1$, $\mathcal A=0$, $c=\pm\tfrac{6}{25}$. (d)~The meromorphic Weierstrass profile \eqref{sold} for $\alpha=0.8$, $\beta=1.3$, $\mathcal A=0$, $c=+6\alpha^2/(25\beta)$, $\mathcal B=2$, $Z_0=0.3$, up to its first pole. In (b)--(d) dots are direct integrations of \eqref{kdv-tw} or \eqref{kdvb-ode}; maximum deviation $1.5\times10^{-11}$.}
\label{fig:branch-a}
\end{figure}

Because the argument of $\wp$ in \eqref{sold} is the exponential $\phi(\xi)$, the composition is in general \emph{meromorphic} in the real variable $\xi$: it is neither periodic nor bounded on $\mathbb R$. We therefore treat \eqref{sold} as a meromorphic comparison family, not as a physical wavetrain; the bounded member is the rational kink \eqref{sold4} with the upper sign and $\mathcal D>0$. The rational profile coincides with the classical Jeffrey--Xu waves \cite{JeffreyXu}, and the elliptic family with Feng's exponential-argument form \cite{Feng2003,Feng2005}. Figure~\ref{fig:branch-a}(c) shows the bounded rational limit.

\section{In-class balances beyond Painlev\'e~I}
\label{sec:inclass}

\subsection{Balance \texorpdfstring{$A=0$, $C=2$}{A=0, C=2}: Painlev\'e~II}
\label{sec:branch-e}

With $\lambda=1$, $Z=\zeta$, $\mu\equiv0$, $a_1=0$, and $b_3=2$ one obtains
\begin{equation}\label{ansa-e}
W_{\zeta\zeta}=a_0W_\zeta+2W^3+b_2W^2+b_1W+b_0,
\end{equation}
the $(0,2)$ dominant balance of Table~\ref{tab:balances}. No $WW_\zeta$ term appears. When the lower coefficients are specialized so that the forcing is linear in the independent variable, \eqref{ansa-e} is the standard second Painlev\'e equation
\begin{equation}\label{PII}
W_{ZZ}=2W^3+ZW+\alpha.
\end{equation}
(The autonomous specialization $a_0=b_0=b_2=0$, $b_1=\mathrm{const}$ yields an elliptic oscillator, not $\mathrm{P_{II}}$.)

\paragraph*{No logarithmic linearization.}
Because $A=0$, the substitution $W=u_\zeta/u$ does \emph{not} linearize \eqref{ansa-e}. With $\mu=0$ one obtains the nonlinear third-order equation
\begin{equation}\label{pv-u-correct}
u_{\zeta\zeta\zeta}=\Bigl(3\frac{u_\zeta}{u}+a_0\Bigr)u_{\zeta\zeta}+(b_2-a_0)\frac{{u_\zeta}^2}{u}+b_1u_\zeta+b_0u,
\end{equation}
so the mixed term $3u_\zeta u_{\zeta\zeta}/u$ is unavoidable. In particular, no coefficient relation such as $B=E$ produces the linear template of Sec.~\ref{sec:reducible} for this balance.

\paragraph*{Elliptic degeneracy and defocusing NLS.}
When $a_0=b_0=b_1=b_2=0$, \eqref{ansa-e} becomes $W_{\zeta\zeta}=2W^3$ with first integral
\begin{equation}\label{pv-fi}
W_\zeta^2=W^4+\mathcal K.
\end{equation}
Setting $Y=W^2$ yields the cubic Weierstrass equation
\begin{equation}\label{pv-Y}
Y_\zeta^2=4Y^3+4\mathcal K\,Y,
\end{equation}
hence $g_2=-4\mathcal K$ and $g_3=0$. This is \emph{not} the $g_2=0$ cubic integral \eqref{en1} of branch~(a), and the fully degenerate equation $W_{\zeta\zeta}=2W^3$ has \emph{no} nonconstant bounded smooth real periodic orbit.

\begin{figure}[ht]
\centering
\includegraphics[width=0.98\textwidth]{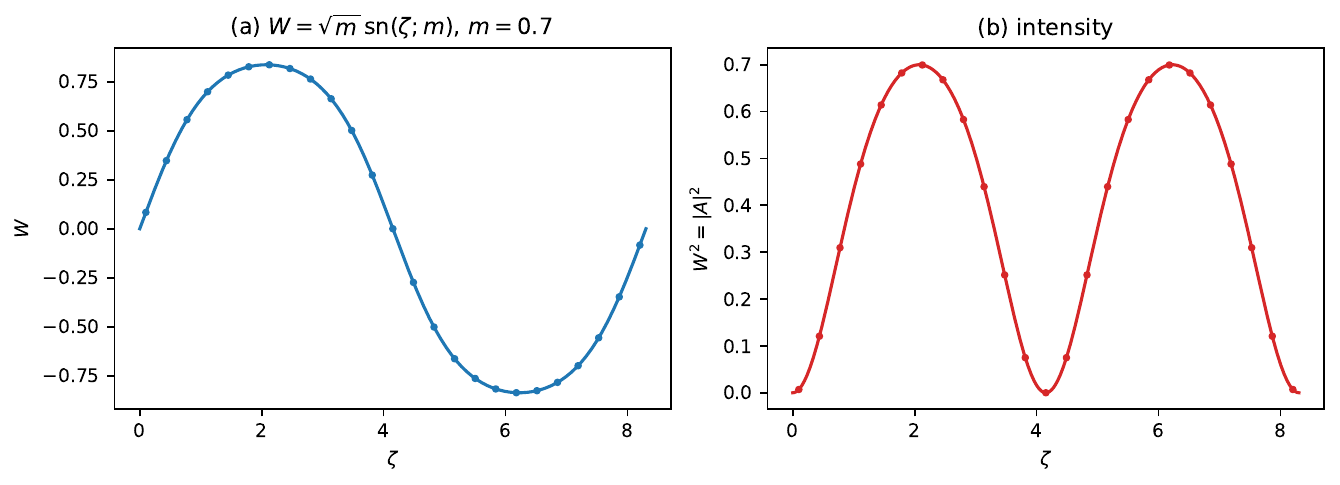}
\caption{Exact defocusing-NLS reduction of balance $(0,2)$. (a)~Amplitude $W=\sqrt{m}\,\mathrm{sn}(\zeta;m)$ solving \eqref{nls-amp} with $m=0.7$, $E=-(1+m)=-1.7$ (line), against direct integration of \eqref{nls-amp} (dots; deviation $1.4\times10^{-11}$). (b)~Intensity $W^{2}=|A|^{2}$; $W$ is the field amplitude, not the intensity.}
\label{fig:nls-sn}
\end{figure}

Bounded cnoidal envelopes require a retained linear term in \eqref{ansa-e}. Precisely this autonomous oscillator arises as an exact traveling-wave reduction of the defocusing cubic nonlinear Schr\"odinger equation. With carrier wave number $k$ and
\begin{equation}\label{nls-defoc}
iA_t+A_{xx}-2|A|^2A=0,\qquad
A(x,t)=Q(\xi)\,e^{i(kx-\omega t)},\qquad
\xi=x-2kt,
\end{equation}
the real amplitude obeys
\begin{equation}\label{nls-Q}
Q_{\xi\xi}=(k^2-\omega)Q+2Q^3.
\end{equation}
A real rescaling $Q=\lambda W$, $\zeta=b\xi$ with $\lambda=b>0$ converts \eqref{nls-Q} into
\begin{equation}\label{nls-amp}
W_{\zeta\zeta}=2W^3+EW,\qquad E=\frac{k^2-\omega}{b^2},
\end{equation}
which is balance $(0,2)$ of Table~\ref{tab:balances} with $A=0$ and vanishing $B,D,F$. The Jacobi solution
\begin{equation}\label{nls-sn}
W(\zeta)=\sqrt{m}\,\mathrm{sn}(\zeta;m),\qquad 0<m<1,
\end{equation}
is available for
\begin{equation}\label{nls-sn-par}
E=-(1+m).
\end{equation}
Equivalently, in the unscaled variables of \eqref{nls-Q},
\begin{equation}\label{nls-par}
Q(\xi)=b\sqrt{m}\,\mathrm{sn}(b\xi;m),\qquad \omega-k^{2}=b^{2}(1+m).
\end{equation}
Here $W$ (equivalently $Q$) is the optical \emph{field amplitude}; the intensity is $|A|^{2}=Q^{2}$ and does \emph{not} satisfy the same cubic second-order ODE. Figure~\ref{fig:nls-sn} shows one period of the sn envelope and the corresponding intensity. This is an elliptic degeneration of the $(0,2)$ balance, distinct from the genuine Painlev\'e-II case \eqref{PII}.

\subsubsection{Physical \texorpdfstring{$\mathrm{P_{II}}$}{PII} reductions}
\label{sec:ex-pii}

\begin{figure}[ht]
\centering
\includegraphics[width=0.98\textwidth]{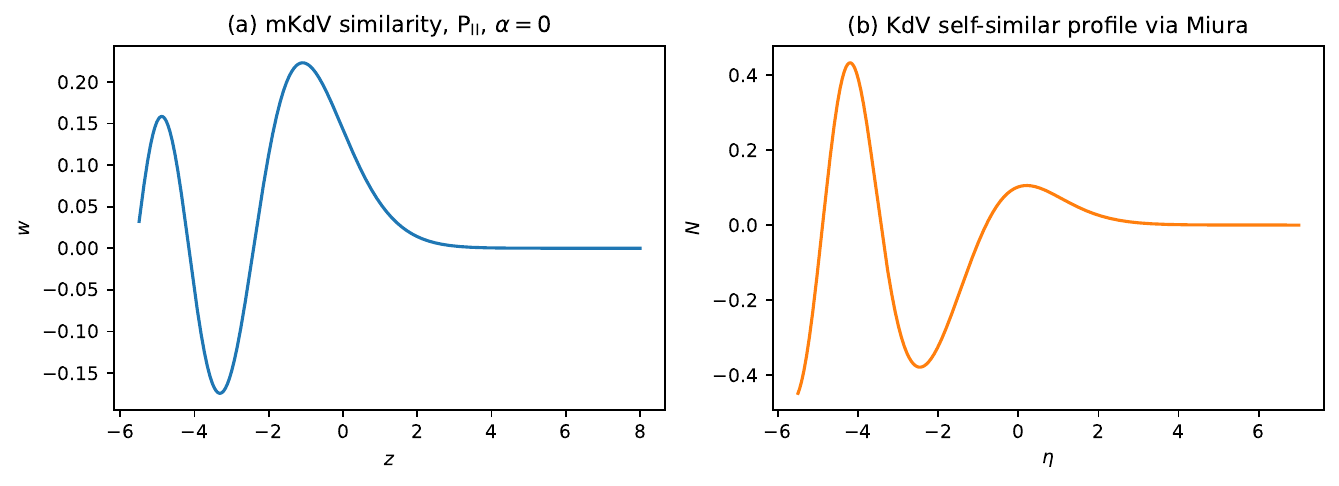}
\caption{In-class Painlev\'e~II examples. (a)~mKdV similarity amplitude $w(z)$ solving \eqref{mkdv-pii} at $\alpha=0$, with $w\sim0.4\,\mathrm{Ai}(z)$ as $z\to+\infty$. (b)~KdV self-similar profile $N(\eta)$ from \eqref{kdv-profile} via the Miura map, seeded by the $\alpha=0$ solution with $P\sim0.5\,\mathrm{Ai}(\eta)$.}
\label{fig:branch-b}
\end{figure}

\paragraph*{mKdV similarity wave.}
The modified Korteweg--de~Vries equation
\begin{equation}\label{mkdv}
v_t-6v^2v_x+v_{xxx}=0
\end{equation}
admits the similarity reduction
\begin{equation}\label{mkdv-sim}
v(x,t)=(3t)^{-1/3}w(z),\qquad z=x\,(3t)^{-1/3},
\end{equation}
which yields the second Painlev\'e equation
\begin{equation}\label{mkdv-pii}
w_{zz}=2w^3+zw+\alpha.
\end{equation}
Figure~\ref{fig:branch-b}(a) shows the bounded Ablowitz--Segur profile of \eqref{mkdv-pii} at $\alpha=0$, the solution with $w\sim k\,\mathrm{Ai}(z)$ as $z\to+\infty$ and $|k|<1$ \cite{AblowitzSegur1977,SegurAblowitz1981}.

\paragraph*{Self-similar KdV field via Miura.}
The KdV equation \eqref{kdv} admits
\begin{equation}\label{kdv-selfsim}
u(x,t)=(3t)^{-2/3}N(\eta),\qquad \eta=x\,(3t)^{-1/3},
\end{equation}
with profile ODE
\begin{equation}\label{kdv-profile}
N_{\eta\eta\eta}+6NN_\eta-\eta N_\eta-2N=0.
\end{equation}
If $P(\eta)$ solves \eqref{PII} with $Z=\eta$, the Miura map $N=-(P_\eta+P^2)$ gives a solution of \eqref{kdv-profile}. The Airy linearization of the associated Riccati equation is available only at half-integer parameter $\alpha=n+\tfrac12$ \cite{ClarksonAiry}; for generic $\alpha$ the profile is a genuine $\mathrm{P_{II}}$ transcendent. Figure~\ref{fig:branch-b}(b) plots $N(\eta)$ from the Ablowitz--Segur seed with $\alpha=0$.

\subsection{Balance \texorpdfstring{$A=-2$, $C=0$}{A=-2, C=0}: Riccati structure}
\label{sec:branch-b}

Here $b_3=0$. With $\lambda=1$ and $Z=\phi(\zeta)=\zeta$ one has $a_1=-2$ and
\begin{equation}\label{ansa4}
W_{\zeta\zeta}=[a_0-2(W+\mu)]W_\zeta+b_2W^2+(b_1+2b_2\mu-2\mu_\zeta)W+b_0+b_1\mu+b_2\mu^2+(a_0-2\mu)\mu_\zeta-\mu_{\zeta\zeta}.
\end{equation}
This is a reducible balance (Table~\ref{tab:balances}): under the constraints
\begin{equation}\label{ric1}
\mu_\zeta=b_2\mu+\frac{b_1}{2},\qquad a_0=2\mu+b_2,
\end{equation}
one obtains the first integral
\begin{equation}\label{ric5}
W_\zeta+W^2=V,\qquad V_\zeta=b_2V+R,
\end{equation}
with $R=b_0-b_{1,\zeta}/2+\mu(b_1-b_{2,\zeta}+b_2\mu)$. For constant $b_i$ with $b_2\neq0$ and $b_1^2>4b_0b_2$, the unshifted Riccati solutions are
\begin{equation}\label{rici3-W}
W(\zeta)=\kappa\tanh\bigl(\kappa(\zeta-\zeta_0)\bigr)\quad\text{or}\quad W(\zeta)=\kappa\coth\bigl(\kappa(\zeta-\zeta_0)\bigr),\qquad \kappa=\frac{\sqrt{b_1^2-4b_0b_2}}{2b_2},
\end{equation}
while the physical variable carries the additive shift $\mu=-b_1/(2b_2)$,
\begin{equation}\label{rici3}
u(\zeta)=W(\zeta)-\frac{b_1}{2b_2},
\end{equation}
which solves
\begin{equation}\label{ansa1}
u_{\zeta\zeta}=\Bigl(-2u+b_2-\frac{b_1}{b_2}\Bigr)u_\zeta+b_2u^2+b_1u+b_0 .
\end{equation}
More generally, for constant $b_i$ the constraints \eqref{ric1} give
\begin{equation}\label{fit1}
\mu=-\frac{b_1}{2b_2}+\mathcal F e^{b_2\zeta},\qquad
a_0=b_2-\frac{b_1}{b_2}+2\mathcal F e^{b_2\zeta},\qquad
R=b_0-\frac{b_1^2}{4b_2}+\mathcal F^2b_2e^{2b_2\zeta},
\end{equation}
and the second equation of \eqref{ric5} gives
\begin{equation}\label{rici1}
V(\zeta)=\frac{b_1^2-4b_0b_2}{4b_2^2}+\mathcal F^2e^{2b_2\zeta}+\mathcal H e^{b_2\zeta},
\end{equation}
with constants $\mathcal F$, $\mathcal H$. The Li\'enard equation with exponentially varying damping $a_0(\zeta)$ in \eqref{fit1} is therefore reduced to the Riccati equation $W_\zeta+W^2=V(\zeta)$, i.e.\ to the linear equation $\psi_{\zeta\zeta}=V\psi$ with $W=\psi_\zeta/\psi$; the choice $\mathcal F=\mathcal H=0$ gives back \eqref{rici3-W}.

\begin{figure}[ht]
\centering
\includegraphics[width=0.98\textwidth]{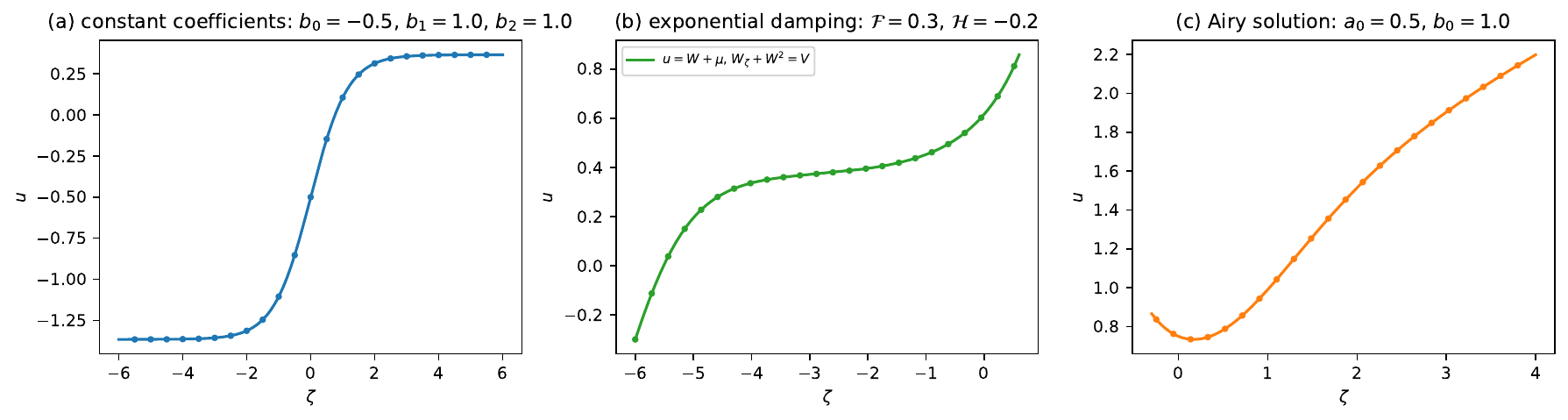}
\caption{Balance $(-2,0)$. (a)~Solution \eqref{rici3} of \eqref{ansa1} for $b_0=-\tfrac12$, $b_1=b_2=1$. (b)~Exponentially varying damping \eqref{fit1} with $\mathcal F=0.3$, $\mathcal H=-0.2$: $u=W+\mu$ from the Riccati equation $W_\zeta+W^2=V$ with \eqref{rici1}. (c)~Airy solution \eqref{mux5} of \eqref{ansa7} for $a_0=\tfrac12$, $b_0=1$, $\mathcal C_0=0$, $\mathcal C_1=0.3$. Lines: closed forms or the Riccati reduction; dots: direct integration of the Li\'enard equation (maximum deviation $1.3\times10^{-10}$).}
\label{fig:riccati}
\end{figure}

\paragraph*{Case $b_2=0$, $b_1=a_{0,\zeta}$: Airy solution.}
The quadratic term of \eqref{ansa4} can be removed instead. With $b_2=0$ and $b_1=a_{0,\zeta}$, Eq.~\eqref{ansa} becomes
\begin{equation}\label{ansa7}
u_{\zeta\zeta}=(-2u+a_0)u_\zeta+a_{0,\zeta}\,u+b_0,
\end{equation}
which is an exact derivative, $(u_\zeta+u^2-a_0u)_\zeta=b_0$, so that
\begin{equation}\label{mux3}
u_\zeta+u^2=a_0u+\int b_0\,d\zeta .
\end{equation}
Equivalently, in \eqref{ansa4} one may choose $\mu$ as a solution of the Riccati equation $\mu_\zeta+\mu^2=a_0\mu$; then $W=u-\mu$ obeys $W_\zeta+W^2=(a_0-2\mu)W+\int b_0\,d\zeta$. For constant $a_0$ and $b_0\neq0$, \eqref{mux3} reads $u_\zeta+u^2=a_0u+b_0\zeta+\mathcal C_0$, and with
\begin{equation}
s=\frac{a_0^2+4(b_0\zeta+\mathcal C_0)}{4\,b_0^{2/3}}
\end{equation}
its general solution is \cite{Vallee}
\begin{equation}\label{mux5}
u(\zeta)=\frac{a_0}{2}+b_0^{1/3}\,\frac{\mathcal C_1\mathrm{Ai}'(s)+\mathrm{Bi}'(s)}{\mathcal C_1\mathrm{Ai}(s)+\mathrm{Bi}(s)} .
\end{equation}
Like \eqref{rici3}, this is a Riccati (linearizable) degeneration, not a generic $\mathrm{P_{II}}$ transcendent. Figure~\ref{fig:riccati} shows the three solutions of this subsection.

\paragraph*{Burgers shock.}
The viscous Burgers equation $u_t+uu_x=\nu u_{xx}$ reduces, with $\xi=x-ct$ and $U=c-2\nu W$, to $W_{\xi\xi}=-2WW_\xi$, i.e.\ balance $(-2,0)$ with vanishing lower coefficients. The Rankine--Hugoniot shock joining $U_->U_+$, which travels with speed $c=(U_-+U_+)/2$, is
\begin{equation}\label{burgers-shock}
U(\xi)=\frac{U_-+U_+}{2}
-\frac{U_--U_+}{2}\tanh\!\left(\frac{U_--U_+}{4\nu}(\xi-\xi_0)\right),
\end{equation}
an elementary Riccati degeneration of \eqref{rici3}, not a genuine Painlev\'e-II transcendent. Figure~\ref{fig:branch-c}(a) shows the unit shock.

\subsection{Reducible balances \texorpdfstring{$(-3,-1)$}{(-3,-1)} and \texorpdfstring{$(-1,1)$}{(-1,1)}}
\label{sec:reducible}

\begin{figure}[ht]
\centering
\includegraphics[width=0.98\textwidth]{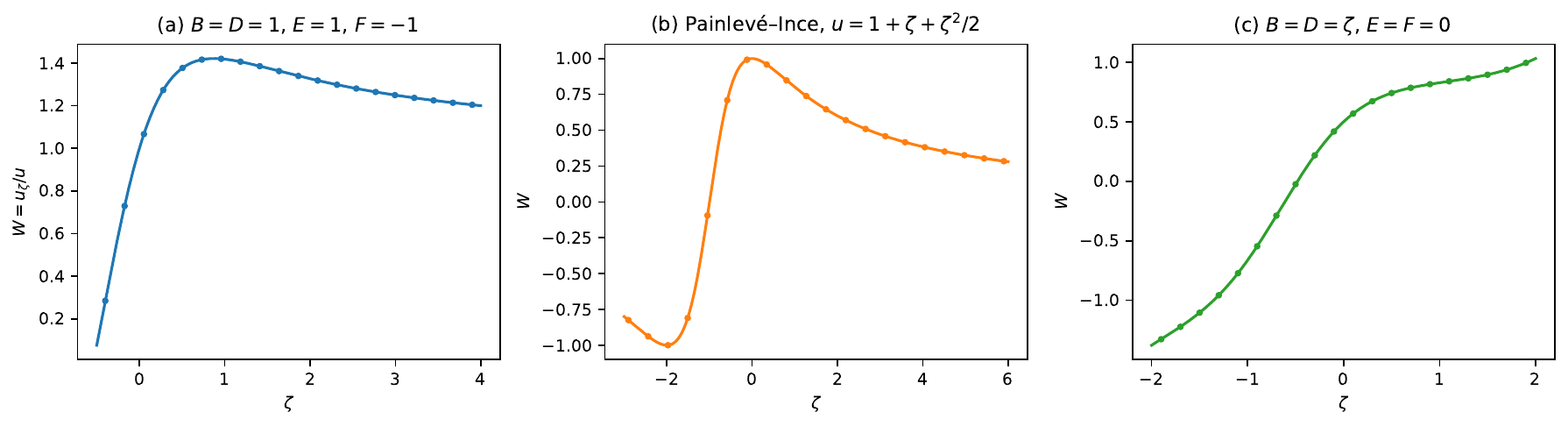}
\caption{Balance $(-3,-1)$ with $B=D$, $W=u_\zeta/u$ (lines) against direct integration of \eqref{ansa-c} (dots; deviation $\le6\times10^{-12}$). (a)~$B=D=1$, $E=1$, $F=-1$: $u=(1+\zeta)e^{\zeta}+\tfrac12e^{-\zeta}$. (b)~Painlev\'e--Ince equation \eqref{pince-canonical}: $u=1+\zeta+\tfrac12\zeta^2$. (c)~Nonautonomous coefficients $B=D=\zeta$, $E=F=0$: $u_{\zeta\zeta}=e^{\zeta^2/2}$, $u=\sqrt{\pi/2}\,\zeta\,\mathrm{erfi}(\zeta/\sqrt2)-e^{\zeta^2/2}+\tfrac12\zeta+2$.}
\label{fig:lin}
\end{figure}

\paragraph*{Balance $(-3,-1)$.}
With $\lambda=1$, $Z=\zeta$,
\begin{equation}\label{ansa-c}
W_{\zeta\zeta}=(-3W+B)W_\zeta-W^3+DW^2+EW+F.
\end{equation}
The logarithmic derivative $W=u_\zeta/u$ converts \eqref{ansa-c} into the third-order equation
\begin{equation}\label{lin}
u_{\zeta\zeta\zeta}=Bu_{\zeta\zeta}+Eu_\zeta+Fu+(D-B)\frac{u_\zeta^2}{u},
\end{equation}
which holds also when $B,D,E,F$ depend on $\zeta$. The choice $B=D$ makes it linear,
\begin{equation}\label{lin2}
u_{\zeta\zeta\zeta}=Bu_{\zeta\zeta}+Eu_\zeta+Fu ,
\end{equation}
and solves only that linearizable subfamily; for $E=F=0$ and an arbitrary function $B=D=q(\zeta)$ it is integrated by two quadratures, $u_{\zeta\zeta}=\mathcal C\,e^{\int q\,d\zeta}$. In particular, the \emph{canonical} Painlev\'e--Ince equation
\begin{equation}\label{pince-canonical}
W_{\zeta\zeta}+3WW_\zeta+W^3=0
\end{equation}
belongs here: $W=u_\zeta/u$ reduces it to $u_{\zeta\zeta\zeta}=0$, so that $W=(c_1+2c_2\zeta)/(c_0+c_1\zeta+c_2\zeta^2)$. Figure~\ref{fig:lin} shows examples of \eqref{lin2}.

\paragraph*{Balance $(-1,1)$.}
With $\lambda=1$, $Z=\zeta$, and $\mu\equiv0$,
\begin{equation}\label{ansa-d}
W_{\zeta\zeta}=(a_0-W)W_\zeta+W^3+b_2W^2+b_1W+b_0.
\end{equation}
The autonomous template $W_{\zeta\zeta}+WW_\zeta-W^3=0$ is a member of the generalized family $W_{\zeta\zeta}+\alpha WW_\zeta+\beta W^3=0$ with $(\alpha,\beta)=(1,-1)$. It is \emph{not} the canonical Painlev\'e--Ince equation \eqref{pince-canonical}, which requires $(\alpha,\beta)=(3,1)$ and $\alpha^2=9\beta$ \cite{Paliathanasis}. It is nevertheless reducible: it is invariant under translations of $\zeta$ and under the scaling $(\zeta,W)\mapsto(\kappa^{-1}\zeta,\kappa W)$, and the substitution $W_\zeta=W^2v(W)$ turns it into the separable equation $Wv\,v_W=-(2v-1)(v+1)$, so it is integrated by quadratures. The constant solutions $v=\tfrac12$ and $v=-1$ give $W=-2/(\zeta-\zeta_0)$ and $W=1/(\zeta-\zeta_0)$, the two residues of Table~\ref{tab:balances}.

\begin{figure}[ht]
\centering
\includegraphics[width=0.98\textwidth]{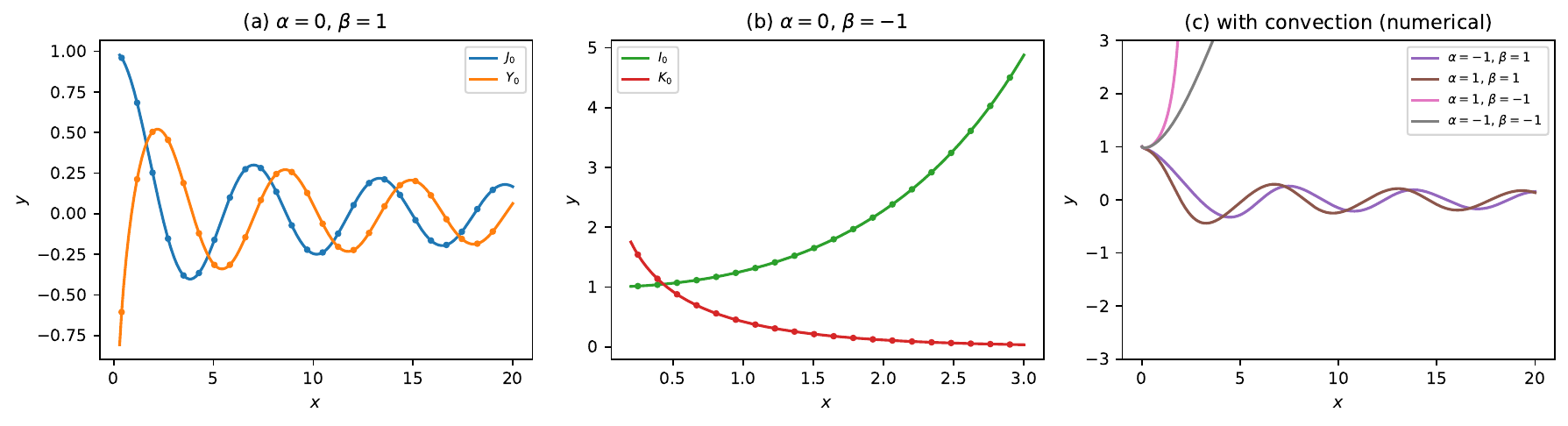}
\caption{Convective aging spring \eqref{aging-x}. (a)~$\alpha=0$, $\beta=1$: $J_0(x)$ and $Y_0(x)$ (lines) against direct integration (dots). (b)~$\alpha=0$, $\beta=-1$: $I_0(x)$ and $K_0(x)$ with direct integration. (c)~Numerical solutions for $\alpha=\pm1$, $\beta=\pm1$ from $y(0.01)=1$, $y_x(0.01)=-1$.}
\label{fig:aging}
\end{figure}

\paragraph*{A nonautonomous member of the class with $A\neq0$.}
The convective ``aging spring''
\begin{equation}\label{aging}
\ddot y+\alpha e^{-t}y\dot y+\beta e^{-2t}y=0
\end{equation}
becomes, with $x=e^{-t}$,
\begin{equation}\label{aging-x}
y_{xx}+\frac{1}{x}y_x+\beta y=\alpha y\,y_x ,
\end{equation}
a Li\'enard equation of the form \eqref{ansa} with $a_1=\alpha$, $a_0=-1/x$, $b_1=-\beta$, $b_0=b_2=b_3=0$, i.e.\ a nonautonomous member of the class with $A\neq0$, $C=0$. Without convection ($\alpha=0$) it is Bessel's equation of order zero: $y=c_1J_0(bx)+c_2Y_0(bx)$ for $\beta=b^2>0$ and $y=c_1I_0(bx)+c_2K_0(bx)$ for $\beta=-b^2<0$, so that in the original time $y(t)=c_1J_0(be^{-t})+c_2Y_0(be^{-t})$ describes an oscillator whose spring constant decays as $e^{-2t}$. For $\alpha\neq0$ the scaling $y=-2W/\alpha$ brings \eqref{aging-x} to the form \eqref{ansa4} of balance $(-2,0)$ with $\mu=0$, $a_0=-1/x$, $b_1=-\beta$, $b_2=b_0=0$, which satisfies neither \eqref{ric1} nor $b_1=a_{0,x}$. Its integrability remains open. Figure~\ref{fig:aging} shows the Bessel limits and numerical solutions with convection.

\section{Equations with an elliptic base}
\label{sec:elliptic-base}

Branches (a) and (e) end, in their elliptic degeneracies, at equations of the form
\begin{equation}\label{ebase}
u_{\zeta\zeta}=2\alpha u^3+6\beta u^2+6\gamma u+2\delta ,
\end{equation}
with constant $\alpha,\beta,\gamma,\delta$: $W_{ZZ}=6W^2$ in \eqref{en1}, and $W_{\zeta\zeta}=2W^3+EW$ in \eqref{nls-amp}. Equation \eqref{ebase} has the first integral $u_\zeta^2=Q(u)\equiv\alpha u^4+4\beta u^3+6\gamma u^2+4\delta u+\epsilon$, and from a root $u_0$ of $Q$
\begin{equation}\label{ebase-sol}
\begin{gathered}
u(\zeta)=u_0+\frac{Q'(u_0)}{4\wp(\zeta-\zeta_0;g_2,g_3)-\frac16Q''(u_0)},\\
g_2=\alpha\epsilon-4\beta\delta+3\gamma^2,\qquad g_3=\alpha\gamma\epsilon+2\beta\gamma\delta-\alpha\delta^2-\gamma^3-\epsilon\beta^2
\end{gathered}
\end{equation}
\cite{Whi}. Following Thomas \cite{Thomas1952}, Herbst \cite{Herbst1956}, deSpautz and Lerman \cite{DL1967} and Klamkin and Reid \cite{KlamkinReid1976}, we ask which second-order equations are solved by $y=F(u)$ with $u$ a solution of the base equation \eqref{ebase}. deSpautz and Lerman answered this question for the base $u''=au+bu^3$; the following theorem treats the general cubic right-hand side.

\begin{theorem}[Elliptic base]\label{thm:ebase}
Let $F_u=g(y)\neq0$. Then $y=F(u)$ solves
\begin{equation}\label{ebase-y}
y_{\zeta\zeta}=\alpha \mathsf{A}(y)+\beta \mathsf{B}(y)+\gamma \mathsf{C}(y)+\delta \mathsf{D}(y)+\mathsf{E}(y)\,y_\zeta^2
\end{equation}
for every solution $u$ of \eqref{ebase} and for all values of the constants $\alpha,\beta,\gamma,\delta$, if and only if the coefficient functions satisfy
\begin{equation}\label{ebase-cond}
\mathsf{D}_y=\mathsf{E}\mathsf{D},\qquad \mathsf{C}_y=\mathsf{E}\mathsf{C}+6,\qquad \mathsf{B}_y=\mathsf{E}\mathsf{B}+\frac{4\mathsf{C}}{\mathsf{D}},\qquad \mathsf{A}_y=\mathsf{E}\mathsf{A}+\frac{2\mathsf{B}}{\mathsf{D}},
\end{equation}
together with the compatibility relation \eqref{ebase-comp} below (which fixes the integration constants of \eqref{ebase-cond}). The coefficient functions are then $\mathsf{E}=g_y/g$, $\mathsf{D}=2g$, $\mathsf{C}=6gu$, $\mathsf{B}=6gu^2$, $\mathsf{A}=2gu^3$, where $u(y)=\int^y g(s)^{-1}ds$, and $F$ is the inverse of
\begin{equation}\label{ebase-comp}
u=\frac{3\mathsf{A}(F)}{\mathsf{B}(F)}=\frac{\mathsf{B}(F)}{\mathsf{C}(F)}=\frac{\mathsf{C}(F)}{3\mathsf{D}(F)}=\int^{F}\frac{ds}{g(s)} .
\end{equation}
\end{theorem}

\begin{proof}
With $y=F(u)$, $y_\zeta=F_uu_\zeta$ and $y_{\zeta\zeta}=F_uu_{\zeta\zeta}+F_{uu}u_\zeta^2$. Setting $F_u=g(y)$ gives $F_{uu}=g\,g_y$ and $u_\zeta^2=y_\zeta^2/g^2$, so by \eqref{ebase}
\[
y_{\zeta\zeta}=g\,(2\alpha u^3+6\beta u^2+6\gamma u+2\delta)+\frac{g_y}{g}\,y_\zeta^2,\qquad u=\int^y\frac{ds}{g(s)} .
\]
Comparing with \eqref{ebase-y} coefficient by coefficient in $\alpha,\beta,\gamma,\delta$ and $y_\zeta^2$ (legitimate because the identity is required for all values of the constants and for all solutions $u$) gives the expressions for $\mathsf{A},\dots,\mathsf{E}$; differentiating them with $u_y=1/g$ gives \eqref{ebase-cond}, and their ratios give \eqref{ebase-comp}. Conversely, if \eqref{ebase-cond} and \eqref{ebase-comp} hold, $g=\mathsf{D}/2$ satisfies $g_y=\mathsf{E}g$, $u=\mathsf{C}/(3\mathsf{D})$ satisfies $u_y=(\mathsf{C}_y\mathsf{D}-\mathsf{C}\mathsf{D}_y)/(3\mathsf{D}^2)=2/\mathsf{D}=1/g$, and \eqref{ebase-comp} gives $\mathsf{B}=6gu^2$, $\mathsf{A}=2gu^3$, so the computation can be reversed. (Integration constants in \eqref{ebase-cond} that violate \eqref{ebase-comp} only redistribute terms among $\alpha,\dots,\delta$, e.g.\ $\mathsf{B}=g(6u^2+k)$ adds $\beta kg$, i.e.\ shifts $\delta$ by $\beta k/2$.)
\end{proof}

\begin{figure}[ht]
\centering
\includegraphics[width=0.98\textwidth]{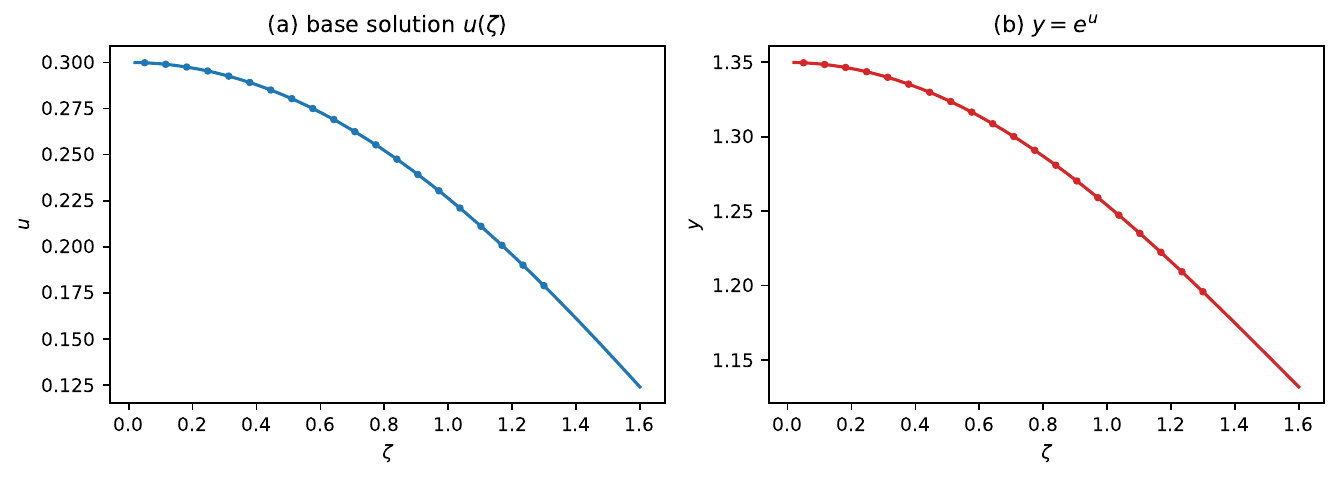}
\caption{Elliptic base. (a)~Solution $u(\zeta)$ of \eqref{ebase} from \eqref{ebase-sol} for $(\alpha,\beta,\gamma,\delta)=(1,0.1,-0.2,0.05)$, $u_0=0.3$, $\epsilon$ fixed by $Q(u_0)=0$, $\zeta_0=0$ (line) against direct integration (dots). (b)~The corresponding solution $y=e^{u}$ of \eqref{ebase-exp} (line) against direct integration of \eqref{ebase-exp} (dots).}
\label{fig:ebase}
\end{figure}

For $\beta=\delta=0$ this is the theorem of deSpautz and Lerman \cite{DL1967}. Since $y=F(u)$ and $u$ is rational in $\wp$ by \eqref{ebase-sol}, every equation \eqref{ebase-y} satisfying \eqref{ebase-cond} is solved by composing $F$ with a rational function of $\wp$. Two examples:
\begin{itemize}
\item $\mathsf{E}=0$: then $\mathsf{D}=2c_1$, $\mathsf{C}=6y+c_2$, $\mathsf{B}=(6y+c_2)^2/(6c_1)$, $\mathsf{A}=(6y+c_2)^3/(108c_1^2)$, and $y=c_1u-c_2/6$; the equation is again a cubic oscillator, and the theorem reduces to an affine change of variables, as in Sec.~\ref{sec:branch-a}.
\item $g(y)=y$, i.e.\ $y=e^{u}$: then $\mathsf{E}=1/y$ and
\begin{equation}\label{ebase-exp}
y_{\zeta\zeta}=2\alpha\,y\ln^3y+6\beta\,y\ln^2y+6\gamma\,y\ln y+2\delta\,y+\frac{y_\zeta^2}{y},
\end{equation}
solved by $y=\exp u(\zeta)$ with $u$ from \eqref{ebase-sol} (Fig.~\ref{fig:ebase}).
\end{itemize}

\section{Broader Painlev\'e context: \texorpdfstring{$\mathrm{P_{III}}$--$\mathrm{P_V}$}{PIII-PV} in nonlinear optics}
\label{sec:broader}

The canonical equations $\mathrm{P_{III}}$--$\mathrm{P_V}$ contain $W_Z^2/W$-type terms and therefore lie \emph{outside} the polynomial class \eqref{ansa2}. The following classical optical reductions are recorded for context only; they are not asserted to solve \eqref{ansa-c}, \eqref{ansa-d}, or \eqref{ansa-e}.

\subsection{Painlev\'e~III: sine--Gordon pulse}
\label{sec:ex-c}

\begin{figure}[ht]
\centering
\includegraphics[width=0.98\textwidth]{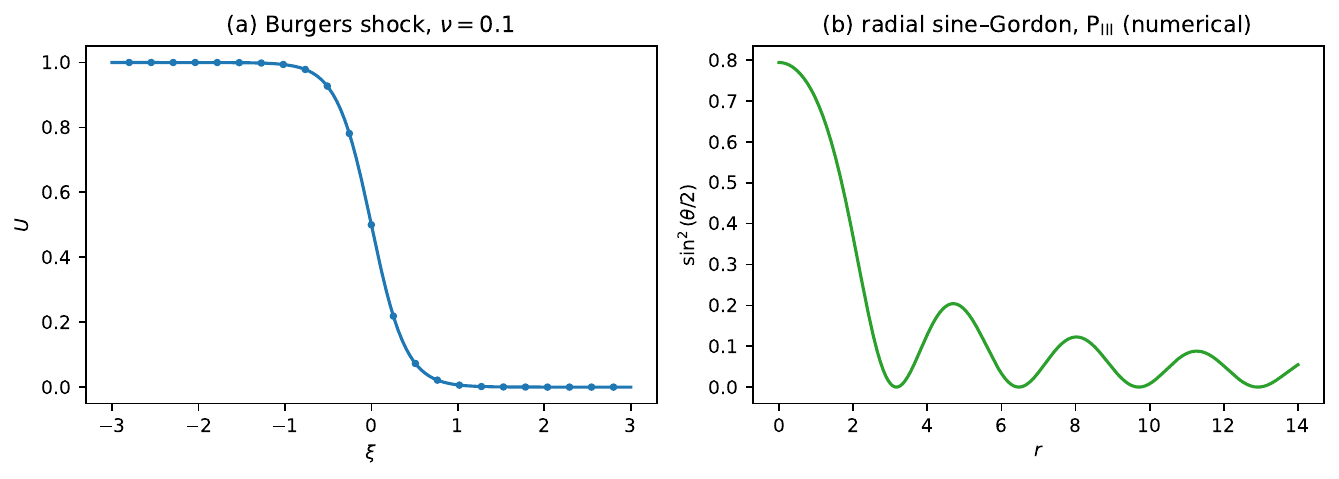}
\caption{(a)~Burgers shock \eqref{burgers-shock} with $U_-=1$, $U_+=0$, $\nu=0.1$ (line) against direct integration of the traveling-wave equation (dots), a Riccati degeneration of balance $(-2,0)$. (b)~Radial sine--Gordon population $\sin^2(\theta/2)$ from \eqref{radial-sg} with $\theta(0)=2.2$ (numerical; canonical $\mathrm{P_{III}}$, outside the polynomial class).}
\label{fig:branch-c}
\end{figure}

The sine--Gordon equation $\theta_{xt}=\sin\theta$ models self-induced transparency in resonant two-level media \cite{Lamb,ILT}. With similarity variable $z=xt$ (or the radial form below), an exponential substitution produces $\mathrm{P_{III}}$. For the regular radial pulse
\begin{equation}\label{radial-sg}
\theta_{rr}+\frac{1}{r}\theta_r+\sin\theta=0,\qquad \theta_r(0)=0,
\end{equation}
the substitution $q=e^{i\theta/2}$ yields
\begin{equation}\label{sg-piiiform}
q_{rr}=\frac{{q_r}^2}{q}-\frac{q_r}{r}-\frac14 q^3+\frac{1}{4q},
\end{equation}
which is Painlev\'e~III with parameters $\alpha=\beta=0$, $\gamma=-1/4$, $\delta=1/4$ \cite{ILT}. (The substitution $q=e^{i\theta}$ produces an equivalent but differently normalized form.) Figure~\ref{fig:branch-c}(b) shows $\sin^2(\theta/2)$, the standard upper-level population for the two-level medium \cite{Lamb}.

\subsection{Painlev\'e~IV: self-similar NLS pulse}
\label{sec:ex-d}

\begin{figure}[ht]
\centering
\includegraphics[width=0.98\textwidth]{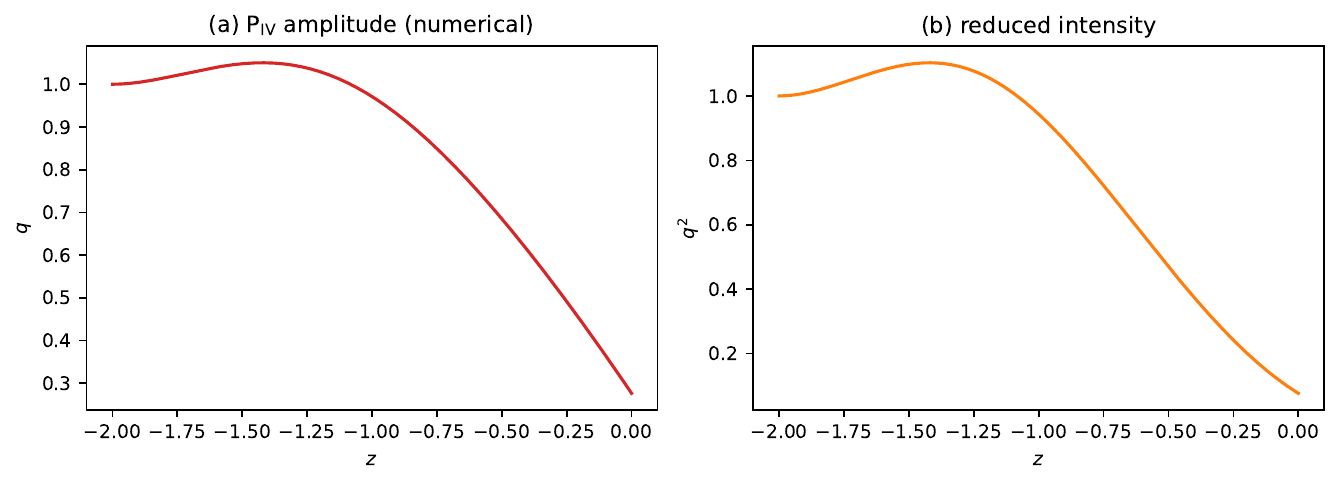}
\caption{Canonical $\mathrm{P_{IV}}$ NLS reduction \cite{Gagnon} (outside the polynomial class). (a)~Similarity amplitude $q(z)$. (b)~Reduced intensity $q^2(z)$ entering \eqref{nls-intensity}.}
\label{fig:branch-d}
\end{figure}

The cubic NLS equation $iA_t+A_{xx}+2\sigma|A|^2A=0$ admits non-translational similarity reductions expressible through Painlev\'e~IV \cite{Gagnon}. In the normalization of \cite{Gagnon}, the reduced amplitude $q(z)$ satisfies
\begin{equation}\label{piv}
q_{zz}=\frac{q_z^2}{2q}+\frac32q^3+4zq^2+2(z^2-\alpha)q+\frac{\beta}{q}.
\end{equation}
The optical intensity is reconstructed by the similarity scaling
\begin{equation}\label{nls-intensity}
|A(x,t)|^2=t^{-1}\bigl|q\bigl(xt^{-1/2}\bigr)\bigr|^2
\end{equation}
(up to a constant factor fixed by the NLS normalization). Figure~\ref{fig:branch-d} plots $q(z)$ and the reduced intensity $q^2(z)$ entering \eqref{nls-intensity}.

\subsection{Painlev\'e~V: pumped Maxwell--Bloch}
\label{sec:ex-e}

\begin{figure}[ht]
\centering
\includegraphics[width=0.72\textwidth]{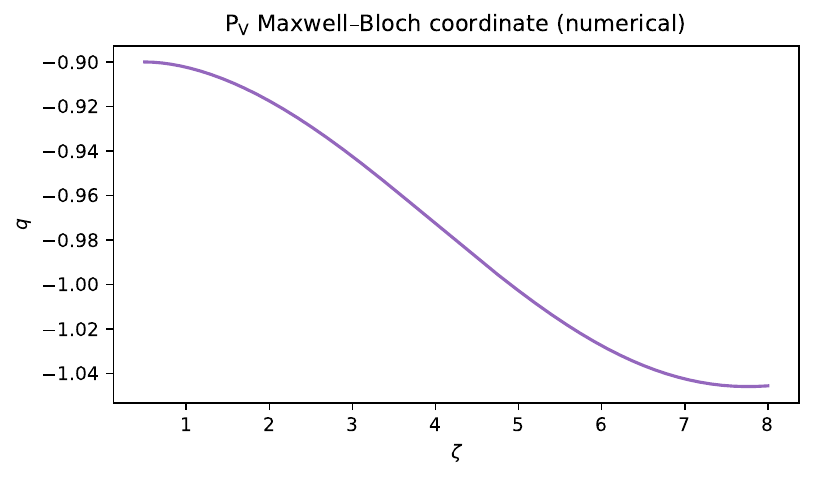}
\caption{Canonical $\mathrm{P_V}$ coordinate of the pumped Maxwell--Bloch reduction \cite{Burtsev,Kitaev} (outside the polynomial class). Field reconstruction requires the formulas of those references.}
\label{fig:branch-e}
\end{figure}

Painlev\'e~V arises from similarity reductions of the pumped or deformed Maxwell--Bloch system \cite{Burtsev,Kitaev}:
\begin{align}\label{pv}
q_{\zeta\zeta}
={}&\left(\frac{1}{2q}+\frac{1}{q-1}\right)q_\zeta^2
-\frac{q_\zeta}{\zeta}
+\frac{(q-1)^2}{\zeta^2}\left(\alpha q+\frac{\beta}{q}\right)
+\frac{\gamma q}{\zeta}
+\delta\frac{q(q+1)}{q-1}.
\end{align}
The electric field, polarization, and inversion are reconstructed from $q$ by model-dependent formulas in \cite{Burtsev,Kitaev}; without those formulas $q$ is only a Painlev\'e coordinate. Figure~\ref{fig:branch-e} displays $q(\zeta)$ itself for the parameter set $\alpha=\beta=\gamma=0$, $\delta=-1/2$.

\section{Conclusions}
\label{sec:concl}

Within Ince's polynomial normal form \eqref{ansa2}, a dominant-balance analysis yields five admissible leading pairs, of which only $(0,0)$ and $(0,2)$ produce genuine Painlev\'e transcendents ($\mathrm{P_I}$ and $\mathrm{P_{II}}$); the remaining balances, where they pass the Painlev\'e test, are reducible, and $\mathrm{P_{III}}$--$\mathrm{P_V}$ lie outside the class. The central result is Theorem~\ref{thm:obstruction}: for the quadratic Li\'enard family with $b_2\neq0$, under the affine group $\mathcal G$, it gives necessary and sufficient conditions for reduction to $W_{ZZ}=6W^2+S(Z)$, expresses $S$ in closed form, establishes the invariant Painlev\'e/elliptic dichotomy, and shows that constant coefficients cannot realize genuine Painlev\'e~I. These statements concern the group $\mathcal G$ only; they do not exclude the possibility that other transformations produce $\mathrm{P_I}$.

Direct physical applications of branch~(a) include the accelerating-KdV Painlev\'e-I profile, the bounded KdV cnoidal wave, and---as an elliptic comparison---the meromorphic KdV--Burgers family of Jeffrey--Xu and Feng. The in-class $\mathrm{P_{II}}$ balance is realized by the mKdV similarity wave and the KdV Miura reduction; its autonomous elliptic degeneration is the exact defocusing-NLS sn-envelope \eqref{nls-sn}. The Burgers shock is an elementary Riccati degeneration of $(-2,0)$, not a genuine $\mathrm{P_{II}}$ transcendent. Classical sine--Gordon, NLS, and Maxwell--Bloch reductions to $\mathrm{P_{III}}$--$\mathrm{P_V}$ appear in Sec.~\ref{sec:broader} only as optical context outside the polynomial class.

The reducible balances are integrated explicitly: $(-2,0)$ by a Riccati first integral, including the Li\'enard equations with exponentially varying damping \eqref{fit1} and the Airy solution \eqref{mux5} when the quadratic term is absent, and $(-3,-1)$ by the third-order equation \eqref{lin}, which is linear for $B=D$ even when the coefficients depend on the independent variable. The elliptic-base theorem (Theorem~\ref{thm:ebase}) extends the deSpautz--Lerman equivalence to the general cubic base: it characterizes the equations \eqref{ebase-y} solved by $y=F(u)$ with $u$ a solution of \eqref{ebase}, that is, by $F$ composed with a rational function of $\wp$.

Two questions remain open. The first concerns the convective aging spring \eqref{aging-x}, a nonautonomous member of the class with $A\neq0$ for which no reduction is known when $\alpha\neq0$. The second concerns Abel equations: for those satisfying Chiellini's condition the general solution follows from two particular solutions \cite{StrobelReid1982}, but whether a superposition rule of this kind exists for the general first-kind Abel equation \eqref{d-4}, and how it would act on the Li\'enard equations of Sec.~\ref{sec:abel}, is not known.

\end{document}